\documentclass[sigconf,nonacm]{acmart}
\usepackage{microtype}

\setcopyright{none}
\renewcommand\footnotetextcopyrightpermission[1]{}

\acmYear{2026}
\copyrightyear{2026}

\usepackage[utf8]{inputenc}
\usepackage{booktabs} 
\usepackage{tabularx} 
\usepackage{caption}
\usepackage{graphicx}
\usepackage{tabularx}
\usepackage[normalem]{ulem}
\usepackage{makecell}
\usepackage{xspace}
\usepackage{booktabs}
\usepackage{multirow}
\usepackage{cleveref} 
\usepackage{lipsum}
\usepackage{enumitem}
\usepackage{amsmath}
\usepackage{float}
\usepackage{adjustbox}
\setlist[itemize]{noitemsep, topsep=0pt}
\usepackage{adjustbox}
\usepackage{subcaption}
\usepackage[normalem]{ulem}
\usepackage{algorithmicx}
\usepackage{algorithm}
\usepackage{algpseudocode}
\usepackage{amsmath}  
\usepackage{booktabs} 
\usepackage{pifont}   
\usepackage{xcolor}   
\usepackage{colortbl} 
\usepackage{graphicx} 

\usepackage{amssymb}
\usepackage{kotex}

\definecolor{Gray}{gray}{0.9} 

\usepackage{soul}
\usepackage{hyperref}
\hypersetup{
    colorlinks=true,
    linkcolor=blue,
    filecolor=magenta,
    urlcolor=cyan,
}

\begin{document}

\title{Uncertainty Aware Decision Making and Safety Guarantees in Proactive Systems with Physical Actuation}

\begin{abstract}
    Proactive systems anticipate human needs and initiate assistance without explicit requests. When assistance involves physical actuation, the system must decide whether, when, and how to intervene under
uncertainty while maintaining safety during execution. This survey examines how uncertainty about human intent, environment, and action outcomes shapes intervention decisions and what safety guarantees apply to those decisions. 
We organize prior work around sources of uncertainty, decision criteria, and execution safeguards. We compare threshold-based decisions, outcome-based objectives, risk constraints, and strategies for deferring action or gathering information. We also review safety filters, runtime assurance, mechanical compliance, and fail-safe recovery. 
Across these methods, we distinguish the outcomes they address, the assumptions they
require, and the time horizons over which their guarantees apply.
A recurring challenge is that deferring an intervention can help resolve uncertainty about human intent while the system still needs to operate safely during the delay. We identify open questions about linking decision risk to physical consequences, coordinating intervention policies with execution safeguards, and evaluating assistance and safety together.
\end{abstract}


\author{Hrishikesh Gawade}
\email{gawade@umich.edu}
\affiliation{%
  \institution{University of Michigan}
  \city{Ann Arbor}
  \state{MI}
  \country{USA}
}

\author{Richard Feng}
\email{rrfeng@umich.edu}
\affiliation{%
  \institution{University of Michigan}
  \city{Ann Arbor}
  \state{MI}
  \country{USA}
}

\author{Jungyeon Koh}
\email{jykoh@umich.edu}
\affiliation{%
  \institution{University of Michigan}
  \city{Ann Arbor}
  \state{MI}
  \country{USA}
}

\maketitle

\section{Introduction}
\label{sec:intro}

Consider a collaborative robot that anticipates when a worker will need the next part during assembly. A timely handover can help the worker continue without interruption, while a premature handover can interrupt the worker or bring the robot in the worker's path. If the worker's intent is unclear, the robot can ask for confirmation. If it is already moving, it must also choose how to control that motion while awaiting a response. This example illustrates two coupled decisions in proactive physical intervention: whether, when, and how to assist under uncertainty, and how to maintain safety while acting or waiting.

Tennehouse's vision of proactive computing called for a shift from human-centered interaction toward human-supervised systems that autonomously sense and act on their surroundings~\cite{tennenhouse2000proactive}.
Over the past two decades, advances in sensing and machine learning, including recent progress in multimodal models and large language models (LLMs) have enabled systems to infer context, anticipate human needs, and initiate assistance without explicit instructions. Conversational agents initiate a dialogue, wearable assistants offer context-aware guidance, and robots can assist with physical tasks. Across these domains, intervention decisions rely on incomplete observations and uncertain inferences about human intent. For a robot sharing a workspace with people, that decision also changes how the robot moves and what physical risks arise.

This survey examines how proactive systems make intervention decisions under uncertainty and under what assumptions those decisions can be carried out safely. We organize the literature around three questions. Where does uncertainty arise? How does it shape action selection? How is safety maintained during execution? We compare approaches based on thresholds, outcome costs, and explicit risk constraints, along with strategies for deferring action or gathering additional information. We then review execution safeguards, including safety filters, runtime assurance, mechanical compliance, and fail-safe recovery.

The methods we review address different outcomes over different time horizons. A predictor may control error on the inputs it accepts, a planner may bound collision probability over a planned trajectory, and a controller may keep the system within a safe set under stated assumptions about dynamics and disturbances. 
Returning to the handover example, asking for confirmation may clarify whether the worker needs the part, while the controller must keep the arm's motion safe throughout the delay. This interaction motivates open questions about how to connect uncertainty about human intent and motion to the physical consequences, how to coordinate intervention policies with execution safeguards, and how to evaluate assistance and safety together.

\section{Background}
\label{sec:background}   
\subsection{Foundations of Proactive Computing} 
\label{foundations_proactive_compt}
Proactive computing enables systems to anticipate human needs or environmental changes and initiate actions without explicit instructions~\cite{Lee2026ProactiveComputing}. Unlike traditional reactive systems, which primarily respond to user commands or predefined triggers, proactive systems autonomously determine whether, when, and how to intervene based on ongoing observations and inferred intentions. 

Despite differences across application domains, proactive computing involves four interconnected processes: \textit{Perception}, \textit{Intent Prediction}, \textit{Context Awareness}, and \textit{Intervention}. 

\begin{itemize}
    \item \textbf{Perception:}
    Acquiring and interpreting information about humans and their surroundings through various sensing modalities. For example, conversational assistants analyze dialogue histories, smart glasses capture egocentric visual and auditory information, and robots perceive objects and human activities through onboard sensors.
    \item \textbf{Intent Prediction:}
    Inferring human goals, needs, or future actions from observed behaviors and interaction histories. This enables proactive systems to anticipate assistance requirements before explicit requests are made.
    \item \textbf{Context Awareness:}
    Integrating perceived information with contextual factors, such as user preferences, ongoing activities, and environmental conditions, to understand the current situation.
    \item \textbf{Intervention:}
    Determining whether, when, and how to initiate assistance based on inferred intentions and contextual information. Interventions range from information delivery to physical actions, depending on the application domain.
\end{itemize}

\subsection{Proactive Computing across Domains}
Proactive computing spans diverse application domains, including conversational AI, wearable assistants, and robotics. While these systems share the goal of anticipating human needs, they differ in their sensing capabilities, intervention mechanisms, and potential consequences of incorrect actions. 

\begin{table}[t]
\centering
\caption{Proactive Computing across Application Domains}
\label{tab:proactive_domains}
\renewcommand{\arraystretch}{1.2}
\setlength{\tabcolsep}{4pt}

\begin{tabularx}{\columnwidth}{
    |>{\raggedright\arraybackslash}p{0.22\columnwidth}
    |>{\raggedright\arraybackslash}X
    |>{\raggedright\arraybackslash}X|
}
\hline
\textbf{Domain}
    & \textbf{Information Source}
    & \textbf{Proactive Intervention} \\
\hline

Conversational AI
    & Dialogue history, user interactions
    & Dialogue initiation, suggestions, guidance \\
\hline

Wearable assistants
    & Egocentric visual/audio sensing, user activities
    & Context-aware notifications, real-time assistance \\
\hline

Robotics
    & Object states, human activities, environmental sensing
    & Physical manipulation, anticipatory assistance \\
\hline

\end{tabularx}
\end{table}

\textbf{Proactive conversational AI.} 
Proactive conversational agents take initiative in interactions by anticipating user needs, guiding conversations, and providing assistance without explicit requests~\cite{deng2025proactive}. For example, \citet{deng2024plug} developed a dialogue policy planner that learns proactive strategies in emotional support, tutoring, and negotiation. However, determining when to initiate interactions remains challenging, as poorly timed or inappropriate interventions may disrupt conversational flow or fail to align with user intentions.

\textbf{Proactive wearable assistants.}
Wearable assistants extend proactive interaction to real-world environments by leveraging continuous multi-modal sensing, particularly egocentric visual and auditory information. By monitoring user activities and surrounding contexts, these systems can anticipate user needs and provide context-aware assistance. 
For example, \citet{yang2025contextagent} integrated sensory observations and user history to identify opportunities for proactive assistance and invoke appropriate tools. Building on this direction, \citet{yang2025proagent} employed on-demand hierarchical perception and context-aware reasoning to support proactive assistance on AR glasses. More recently, \citet{xu2026pro2assist} developed a proactive assistant that continuously tracks task progress using multimodal egocentric perception to provide timely, step-aware assistance during long-horizon procedural tasks. Compared with conversational agents, wearable assistants must account for dynamically changing environmental contexts and user activities, making intervention timely particularly challenging.

\textbf{Proactive robotics.}
Proactive robots anticipate human needs and initiate actions without explicit instructions to facilitate human-robot collaboration (HRI)~\cite{vandenbroek2024proactive}. For example, \citet{patel2023spatiotemporal} proposed a spatio-temporal object modeling approach to predict object movements associated with daily routines, enabling proactive household assistance. 
More recently, \citet{lee2026agentic} introduced a memory-based framework that adapts robotic assistance to recurring user activities. Unlike conversational and wearable assistants, robotic interventions directly affect the physical environment, where incorrect predictions or actions may lead to unintended physical interactions or safety hazards.

\citet{patel2026robots} distinguish three levels of robotic assistance based on whether the robot knows the user's goal and policy. Here, the goal describes what the user seeks to achieve, and the policy describes how the user selects actions to pursue it.

\begin{itemize}
    \item \textit{L0 (Reactive Assistance).}
    Both the user's goal and policy are known. In an assembly task with a predefined work sequence, the robot can hand over a specified part at a designated step.
    \item \textit{L1 (Collaborative Proactive Assistance).}
    The user's goal is known, while the user's policy is unknown. Given a specified assembly goal, the robot can observe how the worker proceeds and decide when to offer the next part.

    \item \textit{L2 (Unprompted Proactive Assistance).}
    Neither the user's goal nor policy is given. The robot uses observations of the worker and the task to infer what the worker is trying to accomplish, anticipate which part may be needed next, and decide whether and when to offer it.
\end{itemize}
These levels characterize the information available to the robot
when choosing how to assist. In physically actuated systems, the
robot must also assess the safety of the selected action under
current operating conditions. For example, the robot may infer
which part the worker needs while remaining uncertain about whether
the worker's hand will cross the planned handover path.

Despite differences in sensing capabilities and intervention mechanisms, proactive systems face a common challenge: deciding when and how to intervene under uncertainty. 
However, the risks associated with incorrect interventions vary across domains, from conversational disruptions and unnecessary notifications to potentially hazardous physical actions. These domain-specific risks highlight the importance of systematically understanding uncertainty sources and developing intervention strategies that balance proactive assistance with potential risks. 

\vspace{-0.5em}
\subsection{Foundations of Learning and Decision-Making}
\label{sec:learning_decision_foundations}

Proactive systems infer user states and select interventions based on environmental context and anticipated outcomes.
Bayesian inference represents uncertainty about latent states, while supervised and reinforcement learning support prediction and policy learning.
Decision objectives and constraints specify how the system evaluates possible outcomes.

\textbf{Bayesian methods.} 
Bayesian inference combines a prior distribution with the likelihood of observed data to obtain a posterior distribution over an unknown parameter. In sequential settings, earlier observations inform the predictive belief, which is then updated using the likelihood of the latest observation. 

For example, a collaborative robot can infer which part a worker needs from observations of task progress. 
Let $g_t$ denote the worker's latent goal at time $t$, and $\theta_{0:t}$ denote the sequence of observations through time $t$.
For each candidate goal $g$, the robot updates its belief $b_t(g)$ as
\begin{equation}
P(g_t = g \mid \theta_{0:t})
    \propto
    P(\theta_t \mid g_t = g, \theta_{0:t-1})
    P(g_t = g \mid \theta_{0:t-1}).
\end{equation}
The intervention policy uses this posterior
to weigh the benefit of a timely handover against the costs of acting prematurely or waiting for more evidence.

\textbf{Supervised learning.}
Supervised learning aims to learn a mapping from inputs to target
outputs using labeled training data~\cite{bishop2006pattern}. In
proactive computing, it can be used to predict user intentions,
recognize activities, or learn intervention decisions from contextual
observations. Given a dataset of labeled examples
$\mathcal{D} = \{(x_i, y_i)\}_{i=1}^{N}$, a model $f_\theta$ is
trained by minimizing a prediction loss:
\begin{equation}
\theta^* = \arg\min_\theta \frac{1}{N}
\sum_{i=1}^{N} \mathcal{L}(f_\theta(x_i), y_i),
\end{equation}
where $\mathcal{L}$ measures the discrepancy between predicted and
target outputs. Its effectiveness depends on the quality and coverage
of training data. Furthermore, conventional prediction losses do not
explicitly account for the long-term consequences of proactive
interventions.

\textbf{Reinforcement learning.}
Reinforcement learning (RL) provides a framework for learning
sequential decision-making policies through interactions with an
environment~\cite{sutton2018reinforcement}. In proactive computing,
at each timestep $t$, an agent observes a state $s_t$, selects an
action $a_t$ (e.g., intervene or remain passive), and receives a
reward $r_t$ based on the outcome. This process is commonly modeled
as a Markov Decision Process (MDP), defined by a tuple
$\mathcal{M} = (\mathcal{S}, \mathcal{A}, P, R, \gamma)$, where
$\mathcal{S}$ and $\mathcal{A}$ represent state and action spaces,
$P$ denotes transition dynamics, $R$ is the reward function, and
$\gamma$ is the discount factor. The objective is to learn a policy
$\pi$ that maximizes the expected cumulative reward:
\begin{equation}
\label{eq:basic_rl}
\pi^* = \arg\max_{\pi} \mathbb{E}_\pi
\left[\sum_{t=0}^{\infty} \gamma^t r_t \right].
\end{equation}
RL therefore explicitly accounts for the long-term consequences of
sequential decisions. However, proactive systems often operate under
partial observability, as user intentions and environmental states
may not be directly observed. Such settings can be modeled as
Partially Observable Markov Decision Processes (POMDPs), where agents
maintain belief states over hidden states based on available
observations~\cite{kaelbling1998planning}.

\textbf{Predictive uncertainty and decision risk.}
Predictive uncertainty concerns inferred states or future outcomes,
whereas decision risk concerns the consequences of acting under
that uncertainty. A confidence threshold can trigger an intervention,
but the same level of confidence can imply different risks depending
on the costs of acting prematurely or waiting.

\textbf{Expected cost and tail risk.}
Writing outcomes as costs, an expected-cost objective minimizes
$\mathbb{E}[Z]$, where $Z$ denotes the random cost of an action or
policy. Although this cost can encode asymmetric consequences, the
objective does not distinguish cost distributions with the same
mean. Risk-averse objectives additionally emphasize adverse outcomes.
Conditional Value-at-Risk (CVaR), for example, measures the average
cost within a specified worst-performing fraction of outcomes
\cite{NIPS2015_64223ccf}. Using $\alpha$ to denote this tail fraction,
\begin{equation}
\operatorname{CVaR}_{\alpha}(Z)
=
\min_{\eta \in \mathbb{R}}
\left\{
\eta + \frac{1}{\alpha}
\mathbb{E}\!\left[(Z-\eta)_{+}\right]
\right\},
\end{equation}
where $(u)_{+}=\max(u,0)$ and $0<\alpha\leq1$. Smaller values of
$\alpha$ emphasize more extreme costs, while $\alpha=1$ recovers
the expected cost~\cite{NIPS2015_64223ccf}.

\textbf{Chance constraints.}
A chance constraint restricts admissible decisions by placing an upper bound on the probability of a specified violation:
\begin{equation}
    \Pr\!\bigl(g(a,\xi)>0\bigr) \leq \delta,
\end{equation}
where $a$ is a decision, $\xi$ is a vector of uncertain quantities, $g(a,\xi)>0$ defines the violation event, and $\delta$ is the maximum permitted violation probability under the assumed uncertainty model. CVaR measures the severity of costs in the upper tail, while a chance constraint limits the probability of a specified event at a single timestep or across a planning horizon. 
In obstacle avoidance, for example, a trajectory-level chance constraint can bound the probability of failure over the planned trajectory~\cite{5970128}.

\textbf{Abstention and information acquisition.}
When evidence is insufficient, a system can withhold a decision
or seek more information. Selective classification trades off
coverage, the fraction of inputs receiving predictions, against
error on accepted inputs~\cite{NIPS2017_4a8423d5}.
Information acquisition instead seeks observations to improve
later decisions, such as collecting data within a certified
region under the model assumptions~\cite{NIPS2017_766ebcd5}.
Deferring a decision about whether to act does not, by itself,
specify how to control the robot safely while it waits.

\section{Taxonomy}
\label{sec:taxonomy}
\subsection{Sources of Uncertainty}
Proactive systems operate under incomplete, noisy, or ambiguous information, introducing uncertainty throughout the decision-making process. Building on the four processes of proactive computing introduced in Section~\ref{foundations_proactive_compt}, we categorize uncertainty into four types: \textit{perception}, \textit{intent}, \textit{context}, and \textit{intervention}.

Perception uncertainty arises from inaccurate or incomplete observations, while intent uncertainty concerns ambiguity in predicting human needs or future actions. Context uncertainty reflects incomplete knowledge of surrounding conditions, whereas intervention uncertainty involves uncertainty about the necessity, appropriateness, or consequences of proactive actions. Table~\ref{tab:uncertainty} illustrates how these uncertainties manifest across proactive assistants and robots.

\begin{table}[t]
\centering
\caption{Uncertainty Sources in Proactive Assistants and Robots}
\label{tab:uncertainty}
\renewcommand{\arraystretch}{1.2}
\setlength{\tabcolsep}{4pt}

\begin{tabularx}{\columnwidth}{
    |>{\raggedright\arraybackslash}p{0.20\columnwidth}
    |>{\raggedright\arraybackslash}X
    |>{\raggedright\arraybackslash}X|
}
\hline
\textbf{Uncertainty}
    & \textbf{Proactive Assistant}
    & \textbf{Proactive Robot} \\
\hline

Perception
    & Misinterpreting user activities
    & Incorrect object detection \\
\hline

Intent
    & Misunderstanding user needs
    & Predicting the wrong human action \\
\hline

Context
    & Incomplete contextual information
    & Uncertain object position or dynamics \\
\hline

Intervention
    & Providing unnecessary assistant 
    & Causing unintended physical interaction \\
\hline

\end{tabularx}
\end{table}

These sources of uncertainty are often interconnected, as errors in perception or intent prediction can propagate to subsequent stages and lead to inappropriate interventions. Importantly, the consequences of uncertainty vary across application domains. While incorrect interventions in conversational assistants may primarily cause inconvenience or disruption, errors in robotic systems can lead to physical safety risks. Therefore, proactive systems must account for both uncertainty and the potential consequences of intervention when making autonomous decisions.


\subsection{Uncertainty-Aware Decision-Making}
\label{sec:uncertainty_decisions}
For unprompted proactive assistance (L2), \citet{patel2026robots} group seven subproblems into grounding, anticipation, and planning. Grounding represents candidate goals and associates observed actions with them. Anticipation involves learning the user's policy, inferring the current goal, and predicting future goals. Planning models the user's costs and selects robot actions in coordination with the user's expected behavior.

In the handover example, goal inference can help identify the worker's current assembly step, while goal anticipation can predict which part the worker may need next. The robot then has to decide whether to offer the part, ask for clarification, or wait for more evidence. That choice depends on the predicted need for assistance, the consequences of acting or waiting, and the risk associated with each option.

Table~\ref{tab:decision_taxonomy} summarizes four complementary
decision criteria for making this choice. A single system can use several criteria, for example by limiting which actions are admissible and then ranking those actions by their expected costs. Execution safeguards govern the robot's physical behavior once it acts or while it waits for more information~\cite{8493361,NIPS2015_64223ccf,NIPS2017_4a8423d5}.
Section~\ref{sec:risk_evaluation_action_selection} compares how representative methods apply these criteria.
\begin{table}[H]
\centering
\caption{Taxonomy of Uncertainty-Aware Decision Criteria}
\label{tab:decision_taxonomy}
\renewcommand{\arraystretch}{1.2}
\setlength{\tabcolsep}{4pt}

\begin{tabularx}{\columnwidth}{
    |>{\raggedright\arraybackslash}p{0.34\columnwidth}
    |>{\raggedright\arraybackslash}X|
}
\hline
\textbf{Category} & \textbf{Decision Criterion} \\
\hline

Threshold-based intervention
    & Accept, reject, or replace an action by comparing a
      decision-relevant estimate with a threshold. \\
\hline

Consequence-sensitive selection
    & Rank actions according to outcome costs and risk preferences. \\
\hline

Risk-constrained action selection
    & Optimize performance over choices satisfying explicit
      safety or risk constraints. \\
\hline

Deferral and information acquisition
    & Withhold commitment or obtain information to support
      subsequent decisions. \\
\hline

\end{tabularx}
\end{table}

\textbf{Threshold-based intervention.}
Threshold-based methods accept, reject, or replace a proposed action by comparing predictive confidence, estimated risk, or a safety margin with a specified limit. 
Recovery RL compares its learned estimate of discounted future constraint violations with
a threshold to determine when control should switch to a recovery
policy~\cite{9392290}. 
\begin{equation}
a_t =
\begin{cases}
a_t^{\mathrm{task}},
    & \widehat{Q}^{\pi}_{\mathrm{risk}}
      (s_t,a_t^{\mathrm{task}}) \leq \epsilon_{\mathrm{risk}}, \\
a_t^{\mathrm{rec}},
    & \text{otherwise},
\end{cases}
\end{equation}
where $a_t^{\mathrm{rec}}$ is sampled from the learned recovery
policy $\pi_{\mathrm{rec}}(\cdot \mid s_t)$. The threshold sets
when the recovery policy takes control, and the recovery policy
determines the replacement action. The reliability of this
decision depends on the accuracy of the learned risk estimate.
A reachability-based safety framework~\cite{8493361} also uses computed safety conditions and confidence in the assumed disturbance bounds to determine when a proposed action should trigger intervention, with a separate safety controller determining the resulting control action.

\textbf{Consequence-sensitive selection.}
Consequence-sensitive methods rank candidate actions by their expected costs or risk-sensitive objectives. Relevant consequences include unnecessary intervention, missed assistance, task disruption, and physical harm. When the user's goal is uncertain, a system can compare how useful an action would be across several plausible goals. For example, \citet{javdani2015sharedautonomyhindsightoptimization} ranks assistance using a belief-weighted cost-to-go over candidate goals.
When severe outcomes matter, CVaR evaluates the mean cost in the upper tail of the cumulative cost distribution~\cite{NIPS2015_64223ccf}. 
Outcome-based ranking can also operate within a set of admissible actions. Dynamic Model Predictive Shielding ranks recovery options by task performance among those that preserve a safe fallback~\cite{NEURIPS2024_b589d927}.

\textbf{Risk-constrained action selection.}
A risk-sensitive objective ranks choices, whereas an explicit risk
constraint limits which actions or policies are admissible.
Chance-constrained path planning bounds trajectory failure
probability under an assumed uncertainty model \cite{5970128}.
Probabilistic shielding restricts actions based on the modeled
probability of eventually reaching an unsafe state \cite{article}.
The scope of a constraint depends on which event or cost it bounds
and over what time horizon.

\textbf{Deferral and information acquisition.}
These methods withhold commitment or seek more information, for
example by observing the environment or asking for clarification.
Selective classification illustrates abstention: it trades off
coverage against error among accepted predictions \cite{NIPS2017_4a8423d5}.
Safe model-based reinforcement learning selects informative
experiments within a certified operating region \cite{NIPS2017_766ebcd5}.
Adaptive shielding uses observations to refine uncertainty bounds
and update permitted behavior \cite{10.1145/3720450}. Clarification
can resolve uncertainty about intent, but it does not determine how
the robot should move or hold position while waiting.

\subsection{Safety Guarantees and Physical Actuation}
While upstream design components infer what the user wants and decides whether it is appropriate and safe to intervene, systems with physical actuation ultimately must guarantee physical actions are performed safely. When proactive robotic systems initiate physical interventions under uncertainty, the execution layer does not need to determine whether upstream inference is correct, only whether the resulting behavior satisfies safety constraints. Unlike conversational assistants where incorrect interventions cause minor disruptions, proactive robots must enforce rigorous execution safeguards to guarantee physical safety. We categorize the challenges of physical safety into three core architectural layers: \textit{State-Space Invariance}, \textit{Mechanical Compliance}, and \textit{Fail-Safe Recovery}.

\textbf{State-space invariance.}
    There exists a risk that a proactive system operating under sensor noise, unmodeled dynamics, epistemic uncertainty, or OOD scenarios proposes controls that push a system outside safe operating domains. This calls for the addition of mathematical and architectural filters that intercept unsafe control proposals before they reach actuators, rather than relying on empirical neural network behavior or heuristic rules.

\textbf{Mechanical compliance.}
    When physical proactive interactions occur in close proximity to humans or unpredictable environments, there exists a risk of hazardous high-impact force transfer, rigid joint behavior, or unyielding physical execution. This adds the need for modulation of the physical dynamics of the system (such as stiffness) when environmental uncertainty or human proximity peaks.
    
\textbf{Fail-safe recovery.}
    There exists a risk that the system enters a crisis condition such as extreme external disturbances, sensor drops, or hardware faults. This can cause the system to cross past normal invariant boundaries into hazardous state-space. This necessitates incorporating fail-safe mechanisms, such as emergency trajectories or braking, to either preemptively bring the robot to a minimal-risk state or recovery safety following a violation of operating boundaries.

\section{Review \& Analysis}
\label{sec:review_n_analysis}

\subsection{Proactive Policy Design and Learning}
\label{sec:proactive_policy}

A fundamental challenge in proactive computing is determining whether, when, and how to intervene without explicit user instructions.
Proactive systems must design or learn intervention policies that map observations, inferred intentions, and contextual information to appropriate actions.
Existing approaches can be broadly categorized into rule-based, supervised learning, prompt-based, reinforcement learning, preference-based learning, and risk-sensitive or safe RL methods, as summarized in Table~\ref{tab:proactive_policy}.

Let $h_t$ denote the observation and interaction history available to the system at time $t$, and let $\mathcal{A}_t$ denote the available intervention options. We write an intervention policy as $a_t \sim \pi(\cdot \mid h_t), a_t \in \mathcal{A}_t$.
The policy may use the history directly or summarize it through an inferred belief about the user's current goal. In a handover task, for example, $\mathcal{A}_t$ can include offering the part, asking for confirmation, and waiting. Rule-based policies specify the conditions for each response, while learning-based approaches derive those decisions from demonstrations, rewards, or preference feedback.

\begin{table}[htbp]
\centering
\caption{Proactive Policy Design and Learning Approaches}
\label{tab:proactive_policy}
\renewcommand{\arraystretch}{1.2}
\setlength{\tabcolsep}{4pt}

\begin{tabularx}{\columnwidth}{
    |>{\raggedright\arraybackslash}p{0.25\columnwidth}
    |>{\raggedright\arraybackslash}p{0.25\columnwidth}
    |>{\raggedright\arraybackslash}X|
}
\hline
\textbf{Category} & \textbf{Approaches} & \textbf{Research Focus} \\
\hline

Rule-based
    & Thresholds, heuristics
    & Predefined intervention conditions \\
\hline

Supervised Learning
    & Classification, SFT
    & Learning intervention decisions from demonstrations \\
\hline

Prompt-based
    & ICL, LLM reasoning, MCTS
    & Context-dependent intervention planning \\
\hline

Reinforcement Learning (RL)
    & MDP, POMDP
    & Optimizing sequential intervention policies \\
\hline

Preference-based
    & DPO, Bayesian preference modeling
    & Learning intervention preferences and clarification strategies \\
\hline

Risk-sensitive / Safe RL
    & CPO, risk-sensitive objectives
    & Learning policies under safety constraints \\
\hline

\end{tabularx}
\end{table}

\textbf{Rule-based.}
These approaches rely on predefined thresholds or heuristic rules to trigger proactive interventions.
For example, \citet{etter2006rule} employed Event-Condition-Action rules to deliver context-aware notifications based on predefined conditions and user preferences. While rule-based approaches offer simple, interpretable, and predictable behavior, fixed intervention rules may struggle to accommodate diverse user preferences and dynamic environments~\cite{liu2026sensing}.

\textbf{Supervised learning.}
These approaches learn intervention policies from labeled data or human demonstrations, typically through classification or supervised fine-tuning (SFT).
Recent studies have explored LLM-generated synthetic data to reduce reliance on costly human annotations.
For example, \citet{zheng2024self} proposed a self-chat distillation framework that generates diverse emotional support conversations using a large teacher model to fine-tune smaller models.
Related approaches leverage role-play and user simulation to generate interaction trajectories for policy learning.
While these methods improve data efficiency, their effectiveness depends on the quality and diversity of training data, and synthetic interactions may not fully reflect real user behaviors.

\textbf{Prompt-based.}
These approaches leverage pretrained large language models (LLMs) to select actions through prompting or in-context learning (ICL), without updating model parameters.
Beyond direct prompting, GDP-Zero~\cite{yu2023prompt} integrated LLM prompting with Monte Carlo Tree Search (MCTS) to simulate future dialogue trajectories and plan goal-oriented dialogue policies without additional training.
Such approaches enable flexible policy planning across diverse contexts but remain dependent on the reasoning capabilities of pretrained models and the reliability of simulated interactions.

\textbf{Reinforcement learning (RL).}
These approaches formulate intervention policy learning as a sequential decision-making problem, often modeled using MDPs or POMDPs.
By optimizing cumulative rewards, RL-based methods can balance the benefits of timely assistance against the costs of unnecessary or disruptive interventions.
For example, \citet{deng2024plug} proposed a plug-and-play dialogue policy planner that combines supervised fine-tuning with reinforcement learning using LLM-based self-play simulations.
However, defining appropriate rewards and obtaining reliable feedback remain challenging, particularly when intervention outcomes depend on uncertain human responses.

\textbf{Preference-based learning.}
These approaches optimize policies based on human preferences rather than relying solely on predefined rewards or action labels.
For example, \citet{wang2023aligning} employed a Bayesian preference modeling to capture preference disagreements and employed contrastive learning for preference alignments.
Similarly, \citet{chen2025learning} introduced a direct preference optimization (DPO)-based method to learn clarification strategies in multi-turn dialogues, rather than directly answering ambiguous requests. 
These studies highlight the importance of accounting for varying preferences and ambiguous intentions, although translating such preferences into personalized intervention policies remains an open challenge.

Beyond these policy design and learning paradigms, recent research has explored adapting proactive behaviors to individual users through memory-based modeling.
For example, \citet{pu2025promemassist} use a working-memory model to decide
when a wearable assistant should deliver a candidate message.
The timing policy scores the message by balancing its expected
value against the cognitive cost of interrupting the user:
\begin{equation}
    U = w_I I + w_R R - (C_D + C_I),
    \label{eq:promemassist_utility}
\end{equation}
where $I$ and $R$ are the importance and relevance of the message, $w_I$ and $w_R$ are their respective weights, $C_D$ is the estimated cost of displacing existing memory content, and $C_I$ is the estimated interference with items in the same modality.
The system delivers the message immediately if $U$ exceeds a threshold, defers it for reevaluation if $U$ is positive but below the threshold, and suppresses it if $U$ is non-positive.
Similarly, \citet{lee2026agentic} introduced a memory-based framework for proactive robots that updates procedural assistance rules based on daily interaction traces.
These studies highlight the potential of memory-driven approaches for personalized and adaptive proactive assistance.

Overall, these approaches differ in how intervention policies are constructed, optimized, and adapted.
While recent advances  have improved proactive policy learning, jointly addressing uncertainty, personalization, and intervention risks remains challenging. Developing adaptive policies that ensure reliable and safe interventions is a promising direction for future research.

\subsection{Uncertainty-Aware Proactive Decision Making}

\label{sec:risk_evaluation_action_selection}

A proactive system must decide whether to accept a proposed action,
replace it, or defer commitment. The four criteria in
Section~\ref{sec:uncertainty_decisions} address different parts of that
decision: what triggers intervention, how outcomes are valued, which
choices are admissible, and what information would justify a different
choice. These criteria can coexist in a single system.
Studies in teleoperation, structured collaboration, and language-instructed
tasks illustrate decision methods that could transfer to unprompted
assistance, but do not directly validate their use in that setting.
Table~\ref{tab:decision_method_comparison} compares representative
methods by the quantity they use, how it affects the decision, and
what their evidence or guarantees support.

\begin{table*}[t]
\centering
\caption{Representative uncertainty-aware decision methods and the scope of their evidence or guarantees.}
\label{tab:decision_method_comparison}
\renewcommand{\arraystretch}{1.1}
\setlength{\tabcolsep}{4pt}

\begin{tabularx}{\textwidth}{
    @{}>{\raggedright\arraybackslash}p{0.20\textwidth}
    >{\raggedright\arraybackslash}p{0.20\textwidth}
    >{\raggedright\arraybackslash}p{0.24\textwidth}
    >{\raggedright\arraybackslash}X@{}
}
\toprule
\textbf{Method}
    & \textbf{Decision quantity}
    & \textbf{Decision effect}
    & \textbf{Scope of evidence or guarantee} \\
\midrule

\multicolumn{4}{@{}l@{}}{\textit{Threshold-based intervention}} \\
Recovery RL~\cite{9392290}
    & Learned discounted violation cost
    & Switches to recovery above a threshold
    & Experimental obstacle avoidance; no certified bound on ever failing. \\
\addlinespace

\multicolumn{4}{@{}l@{}}{\textit{Consequence-sensitive selection}} \\
Shared Autonomy~\cite{javdani2015sharedautonomyhindsightoptimization}
    & Belief-weighted cost-to-go across goals
    & Ranks assistance without selecting one goal first
    & Teleoperation study; does not establish physical safety. \\
CVaR optimization~\cite{NIPS2015_64223ccf}
    & Upper tail of discounted cumulative cost
    & Ranks policies by the severity of high-cost outcomes
    & Robustness for specified budgeted transition perturbations. \\
\addlinespace

\multicolumn{4}{@{}l@{}}{\textit{Risk-constrained action selection}} \\
CPO~\cite{achiam2017constrained}
    & Expected discounted cumulative constraint cost
    & Restricts policy updates using cost budgets
    & Theoretical bound on expected cost overrun, not on individual rollouts. \\
Chance-constrained planning~\cite{5970128}
    & Probability of trajectory failure
    & Excludes plans that fail a conservative risk test
    & Applies under the linear-Gaussian model and over the planning horizon. \\
\addlinespace

\multicolumn{4}{@{}l@{}}{\textit{Deferral and information acquisition}} \\
Selective Classification~\cite{NIPS2017_4a8423d5}
    & Error on accepted predictions versus coverage
    & Withholds low-confidence predictions
    & Statistical bound under sampling assumptions; no guarantee for the response to rejection. \\
CommPlan~\cite{9484239}
    & Expected team reward including communication cost
    & Chooses task actions and whether to ask, inform, or direct
    & Higher shared reward in the study; a separate safety stop protected the workspace. \\
KnowNo~\cite{ren2023robotsaskhelpuncertainty}
    & Calibrated set of candidate actions
    & Proceeds on a singleton; asks for help otherwise
    & Statistical task-completion bound under stated assumptions; no motion-safety guarantee. \\
\bottomrule
\end{tabularx}
\end{table*}

\subsubsection{Threshold-Based Intervention}

\textit{What estimate should trigger action, rejection, or replacement?}
A threshold turns a score into a decision, but its meaning depends on
what the score measures. Recovery RL~\cite{9392290} evaluates a proposed
task action using a learned estimate of expected discounted constraint
violations. If the estimate exceeds a threshold, the system substitutes
an action from a recovery policy. Simulation and physical robot
obstacle-avoidance experiments showed a better trade-off between task
success and constraint violations than the tested baselines. They did
not establish a bound on physical failure: even an accurate discounted
estimate gives less weight to later violations and is not the
undiscounted probability of ever failing.

A reachability-based safety framework~\cite{8493361} makes a related
switch using a different basis for intervention: whether the system can
remain within a modeled safe set. Bayesian assessment helps evaluate
the reliability of disturbance bounds, but the reachability argument
still depends on the modeled dynamics and bounds. The contrast is not
between switching and optimization; it is between a learned trigger
and one supported by an explicit model of what the system can keep safe.

At the prediction layer, Conformal Risk Control~\cite{ICLR2024_f3549ef9}
uses calibration data to choose a threshold for a prediction rule. Under
exchangeability and the paper's conditions on the bounded, monotone loss,
it bounds the expected prediction loss, averaging over the calibration
data and a new example. It does not bound the loss for each input or
certify the safety of acting on the prediction.

A threshold is useful when a decision-relevant score is available and
there is a clear alternative if the proposal is rejected. What it can
justify is limited by the quantity being thresholded and by what is
known about the replacement action.

\subsubsection{Consequence-Sensitive Selection}
\textit{When is acting worthwhile even if the user's goal is uncertain?}
Rather than requiring one goal to cross a confidence threshold, a system can compare what the same action would accomplish under several plausible goals. Shared Autonomy via Hindsight
Optimization~\cite{javdani2015sharedautonomyhindsightoptimization}
illustrates this in assisted teleoperation: it ranks assistance by
belief-weighted cost-to-go rather than committing first to a single
predicted goal. A motion can therefore be useful before the intended
object is clear if several likely targets favor that motion. The
hindsight approximation plans as though the goal becomes known after
the next action, so it does not explicitly value information-gathering
actions. The grasping study found faster completion and less operator
input than predict-then-blend, without a clear preference for either
interface. This supports assisting across plausible goals in the
tested setting, not assuming that unsolicited assistance is welcome.

Risk-sensitive and safe RL extend conventional RL by modifying the
optimization criterion or by changing how the agent explores
\cite{garcia2015comprehensive}. Within the first direction, a classical
alternative to the expected-return criterion in Eq.~\eqref{eq:basic_rl} is minimax optimization, which maximizes expected cumulative reward under the worst modeled scenario~\cite{coraluppi1999risk}:
\begin{equation}
\max_{\pi \in \Pi} \min_{w \in \Omega^\pi}
\mathbb{E}_{\pi,w}(R)
=
\max_{\pi \in \Pi} \min_{w \in \Omega^\pi}
\mathbb{E}_{\pi,w}
\left(
\sum_{t=0}^{\infty} \gamma^t r_t
\right),
\end{equation}
where $\Omega^\pi$ denotes the set of possible uncertainty realizations under policy $\pi$, and $w$ represents a particular realization.
Other objectives express the degree of risk aversion or risk seeking through exponential utility~\cite{chung1987discounted} or a weighted combination of expected return and risk \cite{markowitz1955portfolio,mannor2011mean}.

Expected cost can account for asymmetric consequences, but two policies with the same mean cost can differ substantially in the severity of their worst outcomes.
To distinguish such policies, \citet{NIPS2015_64223ccf} minimize the CVaR of the total discounted cost:
\begin{equation}
    \pi_{\alpha} \in \arg\min_{\pi \in \Pi}
    \operatorname{CVaR}_{\alpha}\!\left(Z^\pi\right),
    \qquad
    Z^\pi = \sum_{t=0}^{\infty} \gamma^t C(x_t,a_t),
\end{equation}
where $C(x_t,a_t)$ is the stage cost and $Z^\pi$ is the random cumulative cost induced by policy $\pi$ under the nominal transition model. Setting $\alpha=1$ recovers expected-cost minimization. Smaller values concentrate the objective on a narrower upper tail.

In the authors' grid-world experiment, each move incurs a unit cost, while a collision incurs a large penalty and terminates the episode. Both policies were computed on the nominal map and tested in 400 trials with perturbed obstacle locations. The CVaR policy ($\alpha=0.11$) incurred a slightly higher mean cost on successful runs ($18.88$ versus $18.14$) and failed in 5 trials, compared with more than 120 failures for the expected-cost policy. 
The formal robustness result concerns a separate property: for a fixed policy, the finite-horizon CVaR equals the worst-case expected cost over transition perturbations subject to a multiplicative budget along each trajectory. An explicit collision probability limit requires a constraint on the collision event itself.

Consequence ranking can also apply after a restriction is enforced: Dynamic Model Predictive Shielding~\cite{NEURIPS2024_b589d927} seeks task progress among recovery choices that preserve backup recoverability rather than
treating every admissible fallback as equivalent.
Expected cost is useful when candidate actions make progress across plausible goals and their downsides are adequately represented. Tail risk matters when rare, severe outcomes would change that ranking. Neither objective by itself rules out an action whose consequences are unacceptable.

\subsubsection{Risk-Constrained Action Selection}

\textit{Which choices should be ruled out, and what assumptions justify
ruling them out?}
An explicit constraint restricts the choices that can be considered;
it does not merely change their ranking. The constrained criterion
maximizes expected return subject to one or more constraints:
\begin{equation}
\begin{aligned}
\max_{\pi \in \Pi} \mathbb{E}_{\pi}(R)
\qquad & \text{subject to} \quad h_i(\pi) \leq \alpha_i,
\quad i=1,\ldots,m,
\end{aligned}
\end{equation}
where $h_i(\pi)$ represents a constraint function and $\alpha_i$
specifies its allowable threshold. Constrained Policy Optimization
(CPO)~\cite{achiam2017constrained} uses trust-region policy updates.
Its analysis bounds how far the expected discounted cumulative
constraint cost can exceed its budget for the theoretical update;
the practical algorithm estimates and approximates that update.
The bound is on the policy's expected cost, not on the outcome of
an individual rollout.

Following \citet{brunke2022safe}, we distinguish three levels of
constraint satisfaction:
\begin{itemize}
    \item \textit{Level I (encouraged satisfaction).}
    Penalties discourage violations, or a constraint caps an aggregate
    measure such as expected cumulative constraint cost. CPO uses the
    latter formulation. Individual trajectories can contain violations
    even when expected cost is within budget.

    \item \textit{Level II (probabilistic satisfaction).}
    Let $c_t^j$ denote constraint function $j$ at time $t$, with
    $c_t^j > 0$ indicating a violation. A pointwise chance constraint
    requires $\Pr(c_t^j \leq 0) \geq 1-\delta_j$ at each timestep
    under the assumed uncertainty model. Meeting this condition
    separately at each step does not give the same probability bound
    for the whole trajectory. A trajectory-level chance constraint
    instead bounds the probability of at least one violation over
    the planning horizon.

    \item \textit{Level III (guaranteed satisfaction).}
    A hard constraint requires $c_t^j \leq 0$ at every timestep for all
    realizations covered by the model and specified uncertainty bounds.
    Different constraints in the same system can use different levels:
    a robot may enforce actuator limits as hard constraints while
    penalizing abrupt motion during a handover.
\end{itemize}

The horizon and event matter as much as the probability threshold.
Chance-constrained path planning~\cite{5970128} restricts a finite
trajectory using conservative collision-probability bounds under a
linear-Gaussian model. Probabilistic Shielding~\cite{article} instead
restricts successive actions using a risk allowance for ever reaching a
modeled unsafe state, without discounting later failures. The former
can exclude otherwise feasible plans through its conservative
approximation; the latter depends on knowing the safety dynamics.
Neither turns an unmodeled hazard into a bounded event.

An aggregate budget is useful when average constraint cost is the
quantity that matters. When any occurrence matters, the event and
horizon need to be specified directly. A hard guarantee is appropriate
when violations are inadmissible, but only where the constraint can
be enforced for the stated operating conditions and uncertainty bounds.

\subsubsection{Deferral and Information Acquisition}

\textit{When should the system abstain, wait for new observations,
actively gather information, or ask a person?}
Selective classification~\cite{NIPS2017_4a8423d5} illustrates abstention:
rejecting some predictions can control error among accepted predictions
under the sampling assumptions, but the rule does not prescribe what to
do after rejection. Passive waiting is a distinct choice: it can be
worthwhile if a useful observation is likely to arrive before delay
becomes costly. Active information gathering changes what can be observed.
This distinction also arises during learning. Safe RL can modify the
exploration process using prior knowledge or risk-based guidance
\cite{garcia2015comprehensive}. Safe model-based
RL~\cite{NIPS2017_766ebcd5}, for example, selects informative experiments
within a region certified using Lyapunov conditions and model confidence
bounds. This requires an initial stabilizing policy and valid confidence
bounds; the stability certificate does not cover every interaction hazard.

When the missing information is held by the user, the decision is not
simply whether the system is uncertain. CommPlan~\cite{9484239} uses
an online POMDP to compare task actions and communication choices.
It weighs the expected benefit of clarification against interruption
cost and models whether a reply will be obtained and interpreted
correctly. A query can improve the robot's information, while informing
or directing a teammate can instead change the teammate's behavior.
The study's higher shared reward supports the value of choosing when
and how to communicate in that task; a separate safety stop protected
the shared workspace.

KnowNo~\cite{ren2023robotsaskhelpuncertainty} asks a different question:
does the calibrated set of candidate actions contain exactly one option?
For a language-instructed task, it proceeds on a singleton and seeks
help otherwise. Its multi-step formulation calibrates over sequences
rather than treating steps within a trajectory as independent. The
completion-rate bound is statistical across new scenarios from the
calibration distribution, with high probability over calibration and
under assumptions including accurate help, grounded inputs, and
successful low-level execution. Unlike CommPlan's expected-reward
criterion, the set-size rule does not explicitly trade interruption
cost against the value of an answer for that particular decision.

In the assembly handover, the robot can start moving the part without
settling on a single goal if the same motion helps across plausible
goals and is admissible. It should ask for clarification if the answer
would change what it should do now, or wait if useful evidence is likely
to arrive before delay becomes costly. Neither asking nor waiting
determines how the arm can safely move or hold position in the meantime.
The next subsection addresses that execution problem.

\subsection{Safety Guarantees and Physical Actuation Safeguards}
To address these physical safety challenges, research focuses on distinct execution-layer mechanisms that filter, adapt, or recover control signals before actuation. Existing approaches can be broadly categorized into \textit{Mathematical Boundaries}, \textit{Runtime Assurance (RTA)}, \textit{Mechanical Compliance}, and \textit{Fail-Safe Recovery}.

\textbf{Mathematical Boundaries.} One approach to prevent proactive controllers from violating physical limits under noise or uncertainty is to formally constrain the states and actions a system can make within legal, collision-free bounds. Rather than relying entirely on empirical neural network behavior or heuristic rules, continuous safety can be guaranteed using mathematical models of system dynamics to prevent failure states under specified assumptions about system dynamics, disturbances, state estimation, and control feasibility. 

A primary paradigm is to use Control Barrier Functions (CBFs) to define forward-invariant safe sets in state-space as detailed in \cite{ames2019control}. \cite{hobbs2021rta} demonstrated how CBF conditions can be incorporated into an optimizer, commonly a real-time quadratic program (QP) for control-affine systems, to select a safe control input in real-time that minimizes deviation from the nominal command. CBF methods have also been extended to discrete-time systems \cite{agrawal2017cbf} and predictive formulations to account for future trajectory safety and intervene before a planned trajectory becomes unsafe \cite{breeden2022pCBF}. Recent extensions to CBFs primarily address the challenges of safety certificate construction, model and measurement uncertainty, control feasibility, and excessive conservatism. Some areas of research include using a DNN to learn CBF bounds \cite{harms2024nCBF}, adaptive CBFs that dynamically adjust constraints online \cite{xia2020aCBF}, bCBFs that determine the bounds by integrating system dynamics from a few safe states \cite{chen2021bCBF}, CBFs resistant to measurement uncertainty \cite{cosner2021robustCBF}, and aggregating multiple backup safe sets into one large safe region \cite{ong2026backupCBF}.

A complementary approach is using Hamilton-Jacobi (HJ) reachability analysis to work backwards from a defined unsafe set. A controller can then be added on top of this to select control inputs that avoid paths to the unsafe set, provided the system begins in a safe state and modeling assumptions hold. Unlike CBF, which enforces conditions for staying in a specific safe set, HJ reachability also explicitly characterizes states associated with possible future hazards. However, the computational cost can grow substantially as state space dimensionality increases \cite{bansal2017hj}. Ongoing research focuses on reducing the curse of dimensionality \cite{herbert2021scalingHJ}, bridging HJ reachability and human intent prediction \cite{bansal2020humanawareHJ}, and creating hybrid CBF and HJ systems \cite{toofanian2023efficientCBF}.

\textbf{Runtime Safety Assurance.} From the previous subsection, mathematical safety constraints define admissible system behavior. System-level runtime assurance (RTA) frameworks encapsulates this to operationalize safety through two primary classes of architectural filter mechanisms: Active-Set Invariance Filters (ASIFs) and Simplex Architectures \cite{hobbs2021rta}. The distinction between the two can be thought of as continuous nudging vs discrete switching to another controller to stay within the safe zone.

ASIFs act as a continuous, online safety filter that monitors and evaluates the incoming control proposal every cycle against safety conditions at every execution timestep. If an action violates safety conditions, ASIFs use an optimizer to apply the minimal perturbation required to keep the system within the safe set \cite{hobbs2021rta}. Further study is being done into faster execution on resource constrained processors by using different solvers for quadratic problems \cite{stellato2020osqp}, extending ASIFs to handle unmodeled or noisy system dynamics \cite{xu2016robustRTA}, and coordinating ASIFs across multiple systems \cite{hibbard2022multiagentASIF}.

Conversely, Simplex architectures enforce safety using discrete switching to a safe backup controller. This framework separates an untrusted, high-performance nominal controller, such as RL agents or DNNs, from a simple, verified safety baseline controller. A lightweight monitor tracks state and actions, and if the continued execution of the primary controller could compromise the system's ability to remain safe, the supervisor switches execution to the safe baseline controller \cite{seto1998simplex}. Currently fields of research involve bi-directional communication between safe baseline and nominal controller to provide guidance to nominal controller before failing \cite{bansal2026coopSimplex} and using a black-box controller as the safety baseline using real-time runtime verification with reachability math \cite{sheikhi2025blackboxSimplex}.

To further extend RTA frameworks, modern systems can incorporate additional features such as formal verification tools to mathematically prove switching safety and bound drift \cite{slagel2024RTAverification}, standardized regulatory frameworks such as the ASTM F3269 standard to wrap complex execution modules within certifiable envelopes \cite{nagarajan2021astmf3269}, or architectures like RTA-IR which dynamically enforces spatial and logical constraints at mission-level around black-box planners during execution \cite{peng2023rtair}.

\textbf{Mechanical Compliance.} 
While mathematical boundaries and RTAs govern software-level decisions, proactive systems interacting directly in a space with humans must also rely on physical compliance to absorb unpredictable disturbances. Because proactive systems act under epistemic uncertainty and live in a dynamic environment, the hardware dynamics itself must also be inherently safe by design. Rather than treating physical contact purely as a hazardous collision, systems utilize impedance and compliance control to modulate how it responds to external forces. This can be done using two primary paradigms that are not mutually exclusive: active compliance and passive compliance.

Active compliance is rooted in impedance control theory, which regulates the dynamic relationship between system motion and external forces rather than pure position or force control. By imposing a virtual mass-spring-damper profile, impedance controllers modulate output forces in response to external forces, ensuring stability and safety \cite{hogan1985impedance}. To extend active compliance to physical human-robot interaction, broad taxonomies formalize the multi-layered requirements of safe physical coexistence \cite{santis2008hri}.

Conversely, passive compliance involves intrinsic joint elasticity to provide safe contact. To ensure control stability under structural joint flexibility, research uses passivity-based impedance control formulations, using joint torque feedback to close the loop \cite{schaffer2007flexible}. Additionally, empirical crash data and biomechanical analysis demonstrate that “No physical collision detection mechanism is fast enough to reduce the impact dynamics of fast and rigid impacts”. Thus, joint level compliance may be necessary to prevent injury during unconstrained collisions \cite{haddadin2007hrimeasurements}.

\textbf{Fail-Safe Recovery.} 
Previous layers of this section focus on preventing systems from entering unsafe situations. The final layer of this section addresses how systems handle fail-safe recovery when nominal bounds are exceeded or anomalies render nominal execution impossible. We categorize the recovery mechanisms in two distinct categories: active recovery (restoring forward-invariance after an explicit boundary breach) versus predictive fallback (intervening while within the safe set to prevent an upcoming boundary breach).

Active recovery focuses on mathematically or policy-driven maneuvers to pull a system back into the safe set after an unexpected disturbance or fault pushes it past nominal bounds. To provide deterministic guarantees on recovery, Exact-Time Recovery CBFs (ExT-CBFs) utilize optimal barrier tracking to guarantee that a perturbed system returns to the safe set within an exact, user-prescribed time window \cite{chen2026extCBF}. For data-driven control, higher level frameworks such as RecoveryRL decouple primary control from dedicated recovery trajectories. While originally formulated for safe RL training, safety critic mechanisms can be adapted during runtime to route control to a specialized recovery agent when the system state drifts out of the explicit safe set \cite{9392290}.

Conversely, predictive fallback operates proactively within the safe set. When faults or severe disturbances occur, these mechanisms intervene when impending boundary violations approach. One method targeted towards humanoid robots monitors a Safe-Stoppability Envelope (SSE). By continuously evaluating whether the current state remains within SSE, the
monitor can automatically trigger fail-safe behavior to execute a fallback trajectory to a balanced, static stop without losing dynamic stability or tipping over \cite{sun2026safestoppability}. Another method targeted towards vehicles uses a lightweight online planner that selects stopping trajectories from a set generated offline. When a system fault occurs, it chooses an optimal path in real-time to safely transition to a minimum risk state \cite{svensson2018trajectory}. Additionally, to further extend fail-safe recovery frameworks, research formally proves recoverability under RTA architectures, incorporating automated verification tools prior to deployment \cite{nigam2023recoverability}.

\begin{table*}[t]
\centering
\caption{Comparison of physical execution safeguards for proactive systems.}
\label{tab:execution_safeguards}
\renewcommand{\arraystretch}{1.2}
\setlength{\tabcolsep}{4pt}

\begin{tabularx}{\textwidth}{
    |>{\raggedright\arraybackslash}p{0.15\textwidth}
    |>{\raggedright\arraybackslash}p{0.20\textwidth}
    |>{\raggedright\arraybackslash}X
    |>{\raggedright\arraybackslash}X|
}
\hline
\textbf{Mechanism}
    & \textbf{Execution Safeguard}
    & \textbf{Advantage}
    & \textbf{Limitation} \\
\hline

\multicolumn{4}{|c|}{\textit{Mathematical boundaries}} \\
\hline
Control Barrier Functions (CBFs)
    & State-space invariance
    & Minimally modifies nominal control commands to enforce safety
    & Depends on valid safety certificates, modeling assumptions,
      and control feasibility \\
\hline
Hamilton--Jacobi Reachability
    & Anticipation of future hazards
    & Accounts for future state evolution and modeled worst-case
      disturbances
    & Computational complexity increases with state-space dimensionality \\
\hline

\multicolumn{4}{|c|}{\textit{Runtime assurance}} \\
\hline
Active-Set Invariance Filters (ASIFs)
    & Online control filtering
    & Preserves nominal intervention behavior where feasible
    & Introduces real-time optimization overhead \\
\hline
Simplex Architectures
    & Backup controller switching
    & Allows complex or untrusted controllers to operate within
      a safety architecture
    & Requires reliable switching conditions and backup control policies \\
\hline

\multicolumn{4}{|c|}{\textit{Mechanical compliance}} \\
\hline
Active Compliance
    & Adaptive physical interaction
    & Modulates interaction dynamics in response to unexpected
      environmental forces
    & Depends on sensing, feedback latency, and controller stability \\
\hline
Passive Compliance
    & Intrinsic mechanical safety
    & Mitigates physical impacts without relying solely on
      software response latency
    & Introduces trade-offs between compliance, precision,
      and mechanical performance \\
\hline

\multicolumn{4}{|c|}{\textit{Fail-safe recovery}} \\
\hline
Active Recovery
    & Restoration of safe operation
    & Mitigates continued exposure to unsafe conditions following
      a disturbance or fault
    & Cannot necessarily reverse physical harm already incurred \\
\hline
Predictive Fallback
    & Preservation of recoverability
    & Enables safe termination of ongoing interventions before
      recoverability is lost
    & May conservatively restrict nominal system operation \\
\hline
\end{tabularx}
\end{table*}

Table~\ref{tab:execution_safeguards} summarizes the advantages and limitations of each classified type of physical execution safeguards.
Mathematical boundaries and runtime assurance mechanisms provide
formal and architectural means of constraining behavior,
but remain dependent on modeling assumptions and computational
resources. Mechanical compliance mitigates physical consequences
that cannot always be anticipated through software-level safety
constraints, while fail-safe recovery mechanisms preserve or restore
safe operating conditions when nominal execution becomes infeasible.
Consequently, no individual mechanism comprehensively addresses
the physical risks associated with uncertain proactive interventions.
Instead, these mechanisms can be combined to reduce dependence on
the correctness of upstream intent predictions and intervention decisions.

\section{Open Challenges \& Future Directions}
\label{sec:open_challenges_n_future_directions}

The analysis in Section~4 identifies several challenges in connecting proactive policy design, uncertainty-aware decisions, and physical safety. A common question across these directions is how a system can decide whether assistance is useful, determine which physical actions are safe, and revisit both judgments as the interaction evolves.

\subsection{Connecting Decision Risk to Physical Consequences}

As discussed in Section~4.3, existing physical safety mechanisms account for uncertainty in the environment, system dynamics, and human behavior through various approaches. Even when an intervention appears useful, confidence about the user's intent does not establish that a particular motion is safe. Uncertainty about the user's state or intent may inform how the system chooses among motions that satisfy the applicable physical safety constraints. This raises a few questions.
\begin{itemize}
    \item {How should uncertainty about human intent or environmental state be translated into an action-specific assessment of harm?}
    \item {How should upstream uncertainty influence how conservatively an approved intervention is physically performed?}
    \item {How can uncertainty of intent be continuously updated throughout an intervention?}
\end{itemize}
Future work should investigate connecting prediction errors to physical consequences, develop standardized interfaces between decision-making and execution layers, and adjust physical execution characteristics, such as movement speed, compliance, and fallback trajectories, without compromising physical safety constraints. This would allow proactive actuation to mitigate physical consequences of incorrect predictions through more conservative execution rather than treating intervention solely as a binary decision.


\subsection{Maintaining Guarantees under Changing Conditions}

As discussed in Section~4.3, existing physical safety mechanisms keep the system constrained during execution. A change in inferred intent can make an intervention unwanted even if its motion remains safe; a change in the workspace can make the same motion unsafe even if assistance is still needed. Some questions that arise in this domain include the following:
\begin{itemize}
    \item {How can proactive interventions be designed to remain safely interruptible throughout execution?}
    \item {What constitutes a suitable fallback state when an intervention becomes unwanted rather than physically unsafe?}
\end{itemize}

Future work could look into modifying existing fallback architectures to handle intervention cancellation and changing user intent as explicit runtime commands/events. Actions could also be decomposed into stages with known safe fallback points, allowing for explicit interruptibility through long physical interventions.

Asking for clarification postpones the intervention decision, not the need to control the system. Future work should determine how long the system can wait safely, when to switch to a fallback if no reply arrives, and what to reassess before resuming after a late reply. A fallback must still be reachable and safe under the conditions that prompted it.




\subsection{Coordinating Policies and Execution Safeguards}

Sections~4.1 and~4.2 discuss learning useful intervention policies, whereas Section~4.3 considers mechanisms that constrain their actions. Combining these components could be used to better understand intent. A few questions in this regard include the following.

\begin{itemize}
    \item {Can feedback from physical execution improve subsequent predictions of user intent?}
    \item {When should modifications made by a safety filter or physical contact trigger reconsideration of the original intervention?}
    \item {How can experiences from previous interventions inform the execution of subsequent interventions? Such as varying pathing, compliance, etc.}
\end{itemize}

Future work could develop bidirectional interfaces between physical safeguards and high-level decision making so that the policy can learn why a safeguard altered or blocked a motion and whether the intervention is still feasible in time to be useful. Another direction could be adjusting intent predictions based on physical contact, such as a user moving a robotic arm to face another part with the intention to redirect the focus to that part. Additionally, future work could investigate the various conditions and metrics to understand how safety interventions can affect future decisions. Some examples of this could include intervention frequency, task completion, physical force applied, etc.


\subsection{Evaluating Proactive Physical Intervention}

\begin{table*}[htbp]
\centering
\caption{Evaluation Practices in Proactive Robotics and Safe Control}
\label{tab:evaluation_comparison}
\renewcommand{\arraystretch}{1.2}
\setlength{\tabcolsep}{4pt}

\begin{tabularx}{\textwidth}{
    |>{\raggedright\arraybackslash}p{0.22\textwidth}
    |>{\raggedright\arraybackslash}p{0.25\textwidth}
    |>{\raggedright\arraybackslash}p{0.27\textwidth}
    |>{\raggedright\arraybackslash}X|
}
\hline
\textbf{Study} & \textbf{Evaluation Setting}
& \textbf{Metrics} & \textbf{Primary Focus} \\
\hline

SLaTe-PRO~\cite{patel2023predicting}
    & Offline prediction; robot case study
    & Object-use prediction
    & Assistance anticipation \\
\hline

Bayesian Assistance~\cite{andriella2025bayesian}
    & Human-subject study
    & Task score, errors, requests
    & Assistance usefulness \\
\hline

GAP~\cite{patel2026robots}
    & Closed-loop simulation
    & F1, actions saved, perturbations
    & Human--robot interaction \\
\hline

CPO~\cite{achiam2017constrained}
    & Constrained-control simulation
    & Reward, constraint cost
    & Safety--performance tradeoff \\
\hline

Safety Filters~\cite{hsu2023safety}
    & Control framework
    & Safety constraints, intervention
    & Safe execution \\
\hline

\end{tabularx}
\end{table*}

Existing studies evaluate proactive assistance and safe control using different experimental settings and metrics, as summarized in Table~\ref{tab:evaluation_comparison}. Proactive robotics research has employed offline prediction benchmarks, human-subject studies, and closed-loop simulations to assess prediction accuracy, task performance, and user responses. In contrast, safe control research typically evaluates task performance alongside constraint costs, safety violations, and the effectiveness of safety mechanisms. Although these evaluations capture important aspects of system behavior, they do not necessarily examine assistance effectiveness, human adaptation, and physical safety within the same interaction.

The distinction between offline and closed-loop evaluation is particularly important because proactive interventions can change both the environment and subsequent user behavior.
For example, \citet{patel2026robots} reported offline F1 scores of 0.634 for SLaTe-PRO and 0.677 for STREAK, compared with 0.216 and 0.002, respectively, in a closed-loop household simulation with an LLM-based offline model. Meanwhile, the closed-loop setup also retrained the models on joint user--robot trajectories, so as not to isolate the effect of user responses. The gap motivates evaluating whether policies that perform well on recorded behavior remain effective when users can respond to their interventions.

Future benchmarks should therefore evaluate the same intervention policies under both open-loop replay and closed-loop interaction. In the handover example, open-loop replay would preserve the worker's recorded behavior, whereas closed-loop evaluation would allow the worker to accept, decline, or delay a response to the robot's offer. Varying intent ambiguity and response delay would help reveal when immediate assistance, clarification, or deferral is appropriate.

Evaluation metrics should capture both the benefits and consequences of proactive interventions. Assistance effectiveness can be measured through unnecessary interventions, missed opportunities to assist, and task completion time, while physical safety can be assessed through constraint violations, minimum separation distance, and the duration of unsafe proximity. For deferred interventions, benchmarks should additionally record latency and the robot's control behavior during the waiting period, including cases with delayed or absent responses. 

Finally, user understanding is an important complementary measure of intervention quality. For example, \citet{lemasurier2024reactive} evaluated robot failure explanations using participants' ratings of understandability and timeliness. Similarly, proactive handover evaluations could assess whether workers understood why the robot pauses or requests clarification and whether the explanation is delivered in time. 
Jointly reporting these measures would provide a more comprehensive assessment of uncertainty-aware proactive intervention.

\section{Conclusion}
\label{sec:conclusion}
Proactive systems must decide whether, when, and how to assist under uncertainty. When assistance involves physical actuation, the system must also maintain safety while carrying out that decision or waiting for more information. This survey examined how uncertainty about user intent, environmental conditions, and action outcomes shapes intervention decisions. We compared threshold-based intervention, consequence-sensitive selection, risk-constrained action selection, and deferral, and reviewed execution safeguards that filter commands, limit physical impacts, or switch to recovery behavior.

A central finding is that the reviewed methods address different outcomes under different assumptions and over different time horizons. A bound on prediction error, a bound on trajectory failure probability, and a guarantee of safe-set invariance each answer a different question. In the handover example, asking for confirmation can clarify whether the worker needs the part, while the controller must manage the arm's motion throughout the delay. The safety of deferring therefore depends on what the robot can safely do while it waits and how it responds if no answer arrives.

Future work should connect uncertainty estimates to the physical consequences of acting or waiting, account for changing operating conditions, and use feedback from execution safeguards to revise intervention plans. Closed-loop evaluations can test these connections by allowing users to respond to the robot's actions and measuring assistance quality, user understanding, and physical safety within the same interaction.


\bibliographystyle{ACM-Reference-Format}
\bibliography{references}


\end{document}